\documentclass{article}
\usepackage{spconf,amsmath,graphicx}

\usepackage{amsmath, amssymb, amsthm, bm}
\usepackage{booktabs}
\usepackage{algorithm}
\usepackage{algpseudocode}
\usepackage[hidelinks]{hyperref} 
\usepackage[expansion=false]{microtype}
\usepackage{cite}
\usepackage{multirow}
\usepackage{physics}

\ninept

\title{DIVERSITY-AWARE SEQUENTIAL SPEAKER ENUMERATION FOR EFFICIENT HYPOTHESIS CLUSTERING AND MERGING IN MULTI-TALKER ASR}
\name{Osamu Take$^1$, Yosuke Kashiwagi$^1$, Alkis Koudounas$^1$, 
      Emiru Tsunoo$^1$, Sichen Jin$^2$, Shinji Watanabe$^2$}
\address{$^1$Sony Group Corporation, Japan \quad $^2$Carnegie Mellon University, USA}
\begin{document}
%
\maketitle
\begin{abstract}
Multi-talker automatic speech recognition (MT-ASR) is a key frontend for conversation analysis. Among end-to-end MT-ASR paradigms, Hypothesis Clustering and Merging (HCM) has empirically outperformed permutation-invariant training and serialized output training, by decoding an overcomplete set of speaker-conditioned hypotheses and merging them via clustering. However, its reliance on a large number of separate decoding passes makes inference costly. Naively reducing those passes degrades accuracy, because independent top-$k$ sampling of hypothesis initiators cannot promote speaker diversity. To address this, we propose HCM with Sequential Speaker Enumeration (HCM-SSE), a training-free re-ranking method that combines the decoder's speaker posterior with a diversity term over precomputed $k$-means speaker-embedding centroids. This probability calibration guides each newly selected speaker candidate to be distinct from those already chosen. On LibriMix with a fine-tuned Whisper medium, HCM-SSE improved the accuracy-efficiency tradeoff of MT-ASR. Under the condition of only four decoding passes, HCM-SSE reduced WER from $34.9\%$ to $30.8\%$ on the noisy three-speaker-mix subset. Further analysis validated HCM-SSE's robust improvement on MT-ASR across Whisper sizes and real-world AMI meeting corpus.
\end{abstract}
\section{Introduction}

Multi-talker automatic speech recognition (MT-ASR)~\cite{cornell26chime} is 
a key frontend for analyzing multi-party conversations such as meetings~\cite{notsofar1, m2met} and everyday dialogue~\cite{chime5, chime6, umbach2019}. Unlike single-speaker ASR, MT-ASR must jointly model linguistic content and speaker assignment for an unknown number of speakers with temporally overlapping utterances~\cite{cetin06_interspeech}, making the task more challenging.

End-to-end (E2E) approaches~\cite{settle2018icassp, seki-etal-2018-purely, kanda20_interspeechjoint} are promising for MT-ASR, as they avoid the error propagation of cascaded modular systems~\cite{kamo23_chime, polok2026csl, kanda2021asru_c} and jointly model linguistic content and speakers.
Several E2E paradigms have been proposed. Permutation-invariant training (PIT)~\cite{yu2017icassp, yu2017interspeech} trains per-speaker transcribers under a permutation-invariant loss. Its complexity grows factorially in the number of speakers $N_\mathrm{spk}$, making training costly and unstable for $N_\mathrm{spk} \geq 3$ speakers. 
Serialized output training (SOT)~\cite{kanda20binterspeech, kanda22interspeech, meng2025mtllm} sidesteps this by collapsing all transcriptions into a single stream delimited by speaker-change tokens, yet decoding length grows and speaker counting degrades empirically as $N_\mathrm{spk}$ increases.

Hypothesis Clustering and Merging (HCM)~\cite{hcm} has been introduced to overcome both the combinatorial cost of PIT and the long-sequence instability of SOT. HCM enumerates $N_{\mathrm{hyp}}~(\gg N_\mathrm{spk})$ speaker candidates via top-$k$ sampling of decoder speaker-token probabilities, decodes a transcription hypothesis conditioned on each candidate, and then clusters and merges these hypotheses. With this nature, HCM empirically showed more robust speaker counting and better transcription accuracy than PIT and SOT did.

The success of HCM, however, comes at the cost of decoding efficiency. HCM must redundantly decode $N_{\mathrm{hyp}}$ separate speaker-conditioned hypotheses (typically $N_{\mathrm{hyp}}=32$~\cite{hcm} or $20$~\cite{sa-hcm, hcm-mtp}) to reliably cover all active speakers. 
These decoding passes make it slower up to $4.8\times$ compared to one-pass approaches such as SOT (Table~\ref{tab:efficiency_results}, Sec.~\ref{subsec:main_result}), posing a practical burden in real-world deployment. 
While naively shrinking $N_{\mathrm{hyp}}$ to a small value (e.g., $4$ or $8$) is a remedy, it causes a performance degradation on MT-ASR~\cite{hcm}. This is because independent top-$k$ speaker enumeration has no mechanism to promote speaker diversity among the selected candidates. 

In this work, we propose HCM-SSE, a training-free extension of HCM with Sequential Speaker Enumeration (SSE). HCM-SSE replaces independent top-$k$ sampling with a sequential, speaker-diversity-aware selection based on Greedy Diversity Re-ranking~\cite{gdr-base, mmr-score-math}. 
At each speaker selection step $i$, the $i$-th speaker candidate is chosen by re-ranking speaker probabilities from the decoder with a diversity-promoting term. This term favors candidates distant from already-selected candidates in speaker feature space. Therefore, unlike vanilla HCM, each new selection is steered toward a speaker distinct from those already-chosen candidates.
This strategy encourages an MT-ASR accuracy-efficiency tradeoff improvement, reducing the number of conditional decoding passes $N_\mathrm{hyp}$ while maintaining the performance at larger $N_\mathrm{hyp}$. 
Experiments on LibriMix show that HCM-SSE with $N_{\mathrm{hyp}} = 4$ and $8$ can safely reduce $N_\mathrm{hyp}$ from 20 to 4 or 8 without severe performance degradation.

\section{Hypothesis Clustering and Merging}
\label{sec:hcm}
HCM~\cite{hcm} is an E2E MT-ASR framework that robustly handles an unknown number of speakers without speaker references at inference. Inference proceeds in three stages: (1)~speaker enumeration, (2)~hypothesis listing, and (3)~clustering and merging, decoupling speaker enumeration from transcription to promote accurate speaker counting and transcription.
To support this procedure, HCM trains a decoder that, given $D$-dimensional encoded mixture features $\bm{x} \in \mathbb{R}^{T \times D}$ over $T$ frames, outputs a sequence $y = [c,\, \bm{t}]$ for a single speaker in the mixture.
Here, $c$ is a discrete speaker token and $\bm{t}$ is the corresponding transcription. Speaker tokens are cluster IDs from $k$-means over the speaker feature space, with $N_{\mathrm{cluster}}$ centroids $\mathcal{E} = \{\bm{e}_n \in \mathbb{R}^d\}_{n=1}^{N_{\mathrm{cluster}}}$.
Specifically, for each speaker $l$ in a training mixture, the token $c_l$ is assigned by using $d$-dimensional speaker embedding function $f_\mathrm{spk} (\cdot)$~\cite{xvector}, which defines the speaker feature space described above, as follows:
\begin{align}
    c_l = \operatorname{argmin}_{n\in\{1, \cdots, N_\mathrm{cluster}\}}\, \bigl\| f_{\mathrm{spk}}(\bm{s}_l^{\mathrm{ref}}) - \bm{e}_n \bigr\|,
    \label{eq:token_assign}
\end{align}
where $\bm{s}_l^{\mathrm{ref}}$ is a reference utterance of speaker $l$.
The decoder is trained via next token prediction on $y = [c,\, \bm{t}]$ 
conditioned on $\bm{x}$, optimizing a standard cross-entropy loss.

\begin{figure}[t]
  \centering
  \vspace{-0mm}
    \includegraphics[width=0.98\linewidth]{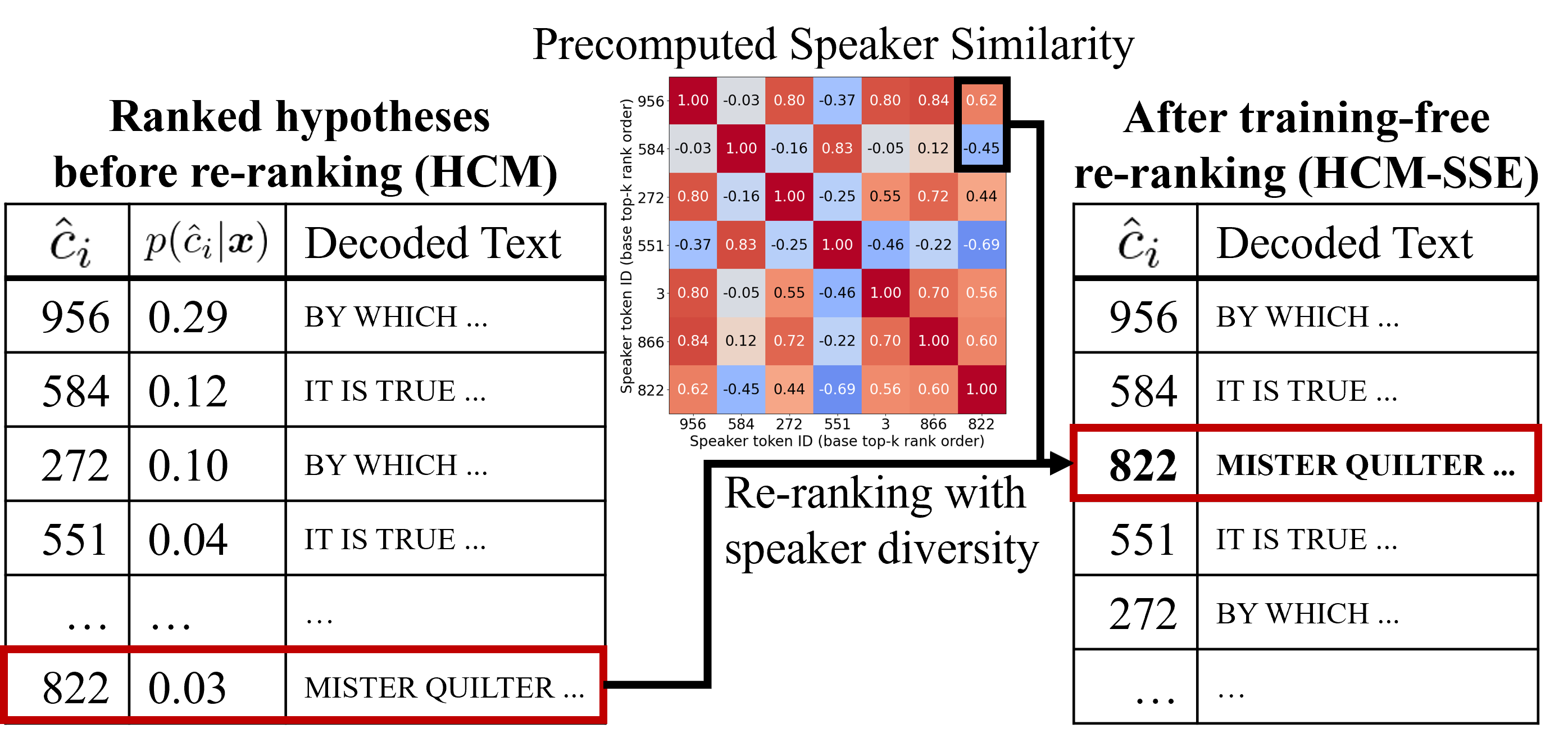}
    \vspace{-4mm}
  \caption{A successful case of speaker-diversity-aware re-ranking in HCM-SSE. A candidate of the third speaker ($\hat{c}_i = 822$), ranked low in vanilla HCM, is promoted by speaker re-scoring with Eq.~\eqref{eq:pstar}.}
  \vspace{-5mm}
  \label{fig:rerank-concept}
\end{figure}
At inference, the trained decoder $p_\mathrm{dec}$ selects $N_{\mathrm{hyp}}$ speaker candidates via top-$k$ sampling:
\begin{align}
    \hat{c}_1, \dots, \hat{c}_{N_{\mathrm{hyp}}}
    = \mathrm{top\text{-}}N_{\mathrm{hyp}}\!\bigl(p_{\mathrm{dec}}(c\mid\bm{x})\bigr),
    \label{eq:topk}
\end{align}
where $N_{\mathrm{hyp}}$ is set above the expected speaker count (e.g., $N_{\mathrm{hyp}} = 20$ or $32$). Each candidate conditions a separate decoding pass:
\begin{align}
    \hat{\bm{t}}_i = \mathrm{Decoder}(\hat{c}_i; \bm{x}),
    \quad i = 1, 2, \dots, N_{\mathrm{hyp}}.
    \label{eq:decode_pass}
\end{align}
$N_{\mathrm{hyp}}$ hypotheses $\{\hat{\bm{t}}_i\}_{i=1}^{N_\mathrm{hyp}}$ are then clustered either in text space~\cite{hcm} or in joint text and speaker feature space~\cite{sa-hcm} by agglomerative hierarchical clustering (AHC)~\cite{ahc}. Then the transcriptions in each cluster are merged via ROVER~\cite{rover}, yielding final speaker-count estimates and per-speaker transcriptions without any prior on $N_{\mathrm{spk}}$. 

HCM is limited in decoding efficiency: it requires $N_{\mathrm{hyp}}$ ($\gg N_\mathrm{spk}$) separate decoding passes, making inference substantially slower than one-pass methods such as SOT. Reducing $N_{\mathrm{hyp}}$ (e.g., to $4$ or $8$) is a natural remedy, but it degrades transcription accuracy~\cite{hcm}. The root cause is the top-$k$ sampling of Eq.~\eqref{eq:topk}: $p_{\mathrm{dec}}(c \mid \bm{x})$ cannot penalize already-listed speaker candidates, so the top-$k$ results can enumerate the same dominant speakers (Fig.~\ref{fig:rerank-concept}). To address this, we propose a training-free speaker re-scoring method (Sec.~\ref{sec:proposed}) based on Greedy Diversity Re-ranking (GDR)~\cite{gdr-base, mmr-score-math}.

\section{Proposed Method}
\label{sec:proposed}
The proposed HCM-SSE replaces the independent top-$k$ speaker enumeration (Eq.~\eqref{eq:topk}) with a sequential, diversity-aware selection based on GDR, without any additional module or model fine-tuning.
The key idea (Fig.~\ref{fig:rerank-concept}) is to re-score the decoder's speaker-token probabilities at each selection step $i$ so that candidates distant from already-selected speakers are preferred. This design guides the enumerated set to span distinct speakers present in the mixture.

We follow prior work in recommendation systems~\cite{gdr-base, mmr-score-math} applying GDR by re-scoring initial scores $\{q_i\}$ using diversity measure $d(\cdot,\cdot)$ averaged over already-selected items. Formally, the GDR-adjusted score for the $i$-th item selection~\cite{mmr-score-math} can be written as:
\begin{align}
    q_i^{\star}
    = q_i + \gamma \cdot \frac{1}{\abs{R}} \sum_{j \in R} d(\mathrm{item}_i,\, \mathrm{item}_j).
    \label{eq:mmr}
\end{align}
$R$ includes indices of already-selected items and $\gamma \geq 0$ controls the diversity-accuracy tradeoff.
In HCM-SSE, $\mathrm{item}_i$ corresponds to speaker candidate $c_i$, $q_i = \log p_{\mathrm{dec}}(c_i \mid \bm{x})$ and $\abs{R}$ is the number of candidates selected so far (i.e., $i-1$ at the $i$-th step). Items are selected greedily via Eq.~\eqref{eq:mmr} to promote the diversity of selected items.

As discussed in Sec.~\ref{subsec:decoding_overhead}, the re-ranking in HCM-SSE introduces minimum computation overhead into the speaker enumeration stage.

\begin{algorithm}[t]
\caption{HCM-SSE, Speaker Enumeration - Hypothesis Listing}
\label{alg:hcm_sse}
\begin{algorithmic}[1]
\Require Encoded mixture $\bm{x}$, decoder $p_{\mathrm{dec}}$,
         pool size $K_{\mathrm{cand}}$, hypothesis count $N_{\mathrm{hyp}}$,
         diversity control $\gamma$, diversity term $d(\cdot,\cdot)$

\State $\mathcal{C}_{\mathrm{pool}} \leftarrow \mathrm{top\text{-}}K_{\mathrm{cand}}\!\bigl(p_{\mathrm{dec}}(c \mid \bm{x})\bigr)$
       \hfill $\triangleright$ Eq.~\eqref{eq:pool}
\State $\mathcal{C}^{(1)} \leftarrow \mathcal{C}_{\mathrm{pool}}$

\State $\hat{c}_1 \leftarrow \operatorname{argmax}_{c \in \mathcal{C}^{(1)}} \log p_{\mathrm{dec}}(c \mid \bm{x})$
       \hfill $\triangleright$ Eq.~\eqref{eq:topk}
\State $\hat{\bm{t}}_1 \leftarrow \mathrm{Decoder}(\hat{c}_1; \bm{x})$
       \hfill $\triangleright$ Eq.~\eqref{eq:decode_pass}
\State $\mathcal{C}^{(2)} \leftarrow \mathcal{C}^{(1)} \setminus \{\hat{c}_1\}$

\For{$i = 2, 3, \dots, N_{\mathrm{hyp}}$}
    \State $\hat{c}_i \leftarrow \operatorname{argmax}_{c \in \mathcal{C}^{(i)}}
           \log p^{\star}(c \mid \bm{x}, \hat{c}_{<i})$
           \hfill $\triangleright$ Eq.~\eqref{eq:greedy}
    \State $\hat{\bm{t}}_i \leftarrow \mathrm{Decoder}(\hat{c}_i; \bm{x})$
           \hfill $\triangleright$ Eq.~\eqref{eq:decode_pass}
    \State $\mathcal{C}^{(i+1)} \leftarrow \mathcal{C}^{(i)} \setminus \{\hat{c}_i\}$
           \hfill $\triangleright$ Eq.~\eqref{eq:pool_iter}
\EndFor

\State \textbf{return} $\{\hat{c}_i\}_{i=1}^{N_{\mathrm{hyp}}}$,\;
       $\{\hat{\bm{t}}_i\}_{i=1}^{N_{\mathrm{hyp}}}$
\end{algorithmic}
\end{algorithm}

\subsection{Re-scoring Speaker Token Distribution by GDR}
Applying Eq.~\eqref{eq:mmr} to log-domain speaker probabilities, we define the GDR-adjusted log-likelihood for the $i(\geq2)$-th speaker candidate as:
\begin{align}
    \log p^{\star}(c_i \mid \bm{x}, \hat{c}_{<i})
    &= \log p_{\mathrm{dec}}(c_i \mid \bm{x})
    + \frac{\gamma}{i-1} \sum_{j=1}^{i-1} d(c_i,\, \hat{c}_j) + C.
    \label{eq:pstar}
\end{align}
Here, $\hat{c}_{<i} = \{\hat{c}_1, \dots, \hat{c}_{i-1}\}$ denotes the set of previously selected candidates, $d(c_i, c_j)$ is a diversity term defined over the $k$-means centroid vectors $\bm{e}_{c_i}$ and $\bm{e}_{c_j}$ used in HCM training (cf.\ Sec.~\ref{sec:hcm}, Eq.~\eqref{eq:token_assign}), and $C$ is a normalization constant independent of speaker candidate $c_i$. 
Through the diversity term, Eq.~\eqref{eq:pstar} explicitly penalizes speaker tokens close to already-selected candidates, guiding sequential enumeration to cover distinct speakers even when $N_{\mathrm{hyp}}$ is small (e.g., $N_\mathrm{hyp} = 4, 8$).

We examine three choices for $d(c_i, c_j)$:
\begin{align}
    d_{\mathrm{logcos}}(c_i, c_j)
    &= \log \max \left[1 - \mathrm{cossim}(\bm{e}_{c_i},\, \bm{e}_{c_j}), \epsilon\right],
    \label{eq:dist_logcos} \\
    d_{\mathrm{L2}}(c_i, c_j)
    &= \bigl\|\bm{e}_{c_i} - \bm{e}_{c_j}\bigr\|_2,
    \label{eq:dist_l2} \\
    d_{\mathrm{cos}}(c_i, c_j)
    &= 1 - \mathrm{cossim}(\bm{e}_{c_i},\, \bm{e}_{c_j}).
    \label{eq:dist_cos}
\end{align}
$\mathrm{cossim}(\cdot, \cdot)$ denotes the cosine similarity between centroids,
and $\epsilon$ is a 
positive constant for numerical stability, set to $10^{-8}$ in Sec.~\ref{sec:setup}.

We also consider the case $\gamma \to \infty$, where the initial speaker term $\log p_{\mathrm{dec}}(c_i \mid \bm{x})$ vanishes and the selection is governed entirely by diversity terms: $ \log p^\star(c_i \mid \bm{x}, \hat{c}_{<i}) = \frac{1}{i-1}\sum_{j=1}^{i-1} d(c_i,\, \hat{c}_j) + C$.

\subsection{Candidate Pre-selection Pool}
\label{subsec:cand-preselect}
Applying Eq.~\eqref{eq:pstar} over the full vocabulary of $N_{\mathrm{cluster}}$ centroids may erroneously promote acoustically irrelevant speaker tokens simply because they are geometrically distant from any of $\hat{c}_{<i}$. To ensure the acoustic faithfulness, we introduce a pre-selection pool:
\begin{align}
    \mathcal{C}_{\mathrm{pool}}
    = \mathrm{top\text{-}}K_{\mathrm{cand}}\!\bigl(p_{\mathrm{dec}}(c \mid \bm{x})\bigr),
    \label{eq:pool}
\end{align}
where $K_{\mathrm{cand}}$ satisfies $N_{\mathrm{hyp}} \leq K_{\mathrm{cand}} \ll N_{\mathrm{cluster}}$ (e.g., $N_{\mathrm{hyp}} = 4, K_{\mathrm{cand}} = 20$). All subsequent sequential selections are strictly confined to $\mathcal{C}_{\mathrm{pool}}$, ensuring every evaluated candidate is plausible.

We further enforce sampling without replacement by removing previously selected candidates at each step:
\begin{align}
    \mathcal{C}^{(i)}
    = \mathcal{C}_{\mathrm{pool}} \setminus \{\hat{c}_1, \dots, \hat{c}_{i-1}\}.
    \label{eq:pool_iter}
\end{align}
Then for $i\geq 2$, the $i$-th candidate is chosen greedily as:
\begin{align}
    \hat{c}_i
    = \operatorname{argmax}_{c \in \mathcal{C}^{(i)}}
      \left[
        \log p_{\mathrm{dec}}(c \mid \bm{x})
        + \frac{\gamma}{i-1} \sum_{j=1}^{i-1} d(c,\, \hat{c}_j)
      \right].
    \label{eq:greedy}
\end{align}
The complete procedure of speaker enumeration and hypothesis listing in HCM-SSE is summarized in Algorithm~\ref{alg:hcm_sse}.
The obtained speaker candidates and transcriptions $\{(\hat{c}_i, \hat{\bm{t}}_i)\}_{i=1}^{N_{\mathrm{hyp}}}$ are passed to the 
clustering and merging stage same as conventional HCM 
(Sec.~\ref{sec:hcm}), yielding the final speaker count 
and per-speaker transcriptions.

\subsection{Decoding Overhead of HCM-SSE}
\label{subsec:decoding_overhead}
The computational overhead of HCM-SSE over vanilla HCM is negligible. Pairwise centroid distances can be precomputed and cached, and the re-ranking via Eq.~\eqref{eq:greedy} requires only $\mathcal{O}(K_{\mathrm{cand}} \times N_{\mathrm{hyp}})$ arithmetic operations per step, far smaller than a single decoding pass (Eq.~\eqref{eq:decode_pass}). HCM-SSE can safely reduce the number of conditional decoding passes $N_\mathrm{hyp}$ while maintaining MT-ASR performance by promoting speaker diversity through Eq.~\eqref{eq:pstar}.

\section{Experimental Setup}
\label{sec:setup}

\subsection{Dataset}
\label{subsec:exp-data}
We evaluated our method on LibriMix~\cite{cosentino2020librimix}. 
We trained models on noisy and clean mixtures of one-, two- and three-speaker speech and evaluated them on two- and three-speaker-mix subsets.
Following the ESPnet~\cite{watanabe2018espnet} SOT recipe,\footnote{\href{https://github.com/espnet/espnet/tree/master/egs2/librimix/sot_asr1}{github.com/espnet/espnet/tree/master/egs2/librimix/sot\_asr1}}
we simulated overlap by staggering the start time of consecutive speakers by an offset uniformly sampled between 1.0 and 1.5 seconds. 
For ablation studies on the HCM series (Sec.~\ref{subsec:ablation}), we used real meeting recordings from AMI~\cite{ami}, segmented into chunks of up to 30 seconds via utterance-group segmentation~\cite{kanda21interspeech} using lhotse~\cite{lhotse} and the DiCoW recipe~\cite{polok2026csl}. 
AMI-adapted models were trained on a mixture of individual headset microphone (IHM) and single distant microphone (SDM) recordings, and evaluated on the multi-speaker segments of AMI-SDM.

\subsection{Model Architecture and Implementation Details}
\label{subsec:exp-impl}
All SOT and HCM models were implemented using ESPnet, initialized upon pre-trained Whisper medium~\cite{whisper}.

\textbf{Discretizing Speaker Embedding.} Following prior work~\cite{hcm}, speaker embedding $f_\mathrm{spk}(\cdot)$ were derived from a TitaNet-Large model~\cite{titanet} fine-tuned on the target-speaker ASR task~\cite{moriya22interspeech}. The $N_\mathrm{cluster}=1024$ centroid dictionary $\mathcal{E}$ was obtained via $k$-means clustering of speaker embeddings extracted from the VoxCeleb1~\cite{voxceleb} training corpus.
During HCM training on LibriMix, the reference utterance $\bm{s}_l^{\mathrm{ref}}$ (cf. Eq.~\eqref{eq:token_assign}) was the pre-mixing clean LibriSpeech~\cite{panayotov2015librispeech} recording for speaker $l$ in the LibriMix mixture. 
For AMI (Sec.~\ref{subsec:ablation}), $\bm{s}_l^{\mathrm{ref}}$ was the time-aligned segment of speaker $l$'s individual headset recording for the same utterance group, with silences trimmed.

\textbf{Training Configuration.} For both HCM and SOT, full fine-tuning of Whisper medium was performed using the Adam optimizer with a peak learning rate of $5.0 \times 10^{-6}$ scheduled with linear warm-up and cosine decay. Batch bins were set to $4.0 \times 10^7$ samples. Training ran for $10$ epochs. The final checkpoints were averaged checkpoints of top-5 validation token accuracy.

\textbf{Clustering and Merging.} Following Sec.~\ref{sec:hcm}, we perform AHC on normalized edit distance with a clustering threshold of $0.5$. ROVER~\cite{rover} is used for intra-cluster hypothesis merging.

\begin{figure}[t]
  \centering
    \includegraphics[width=0.75\linewidth]{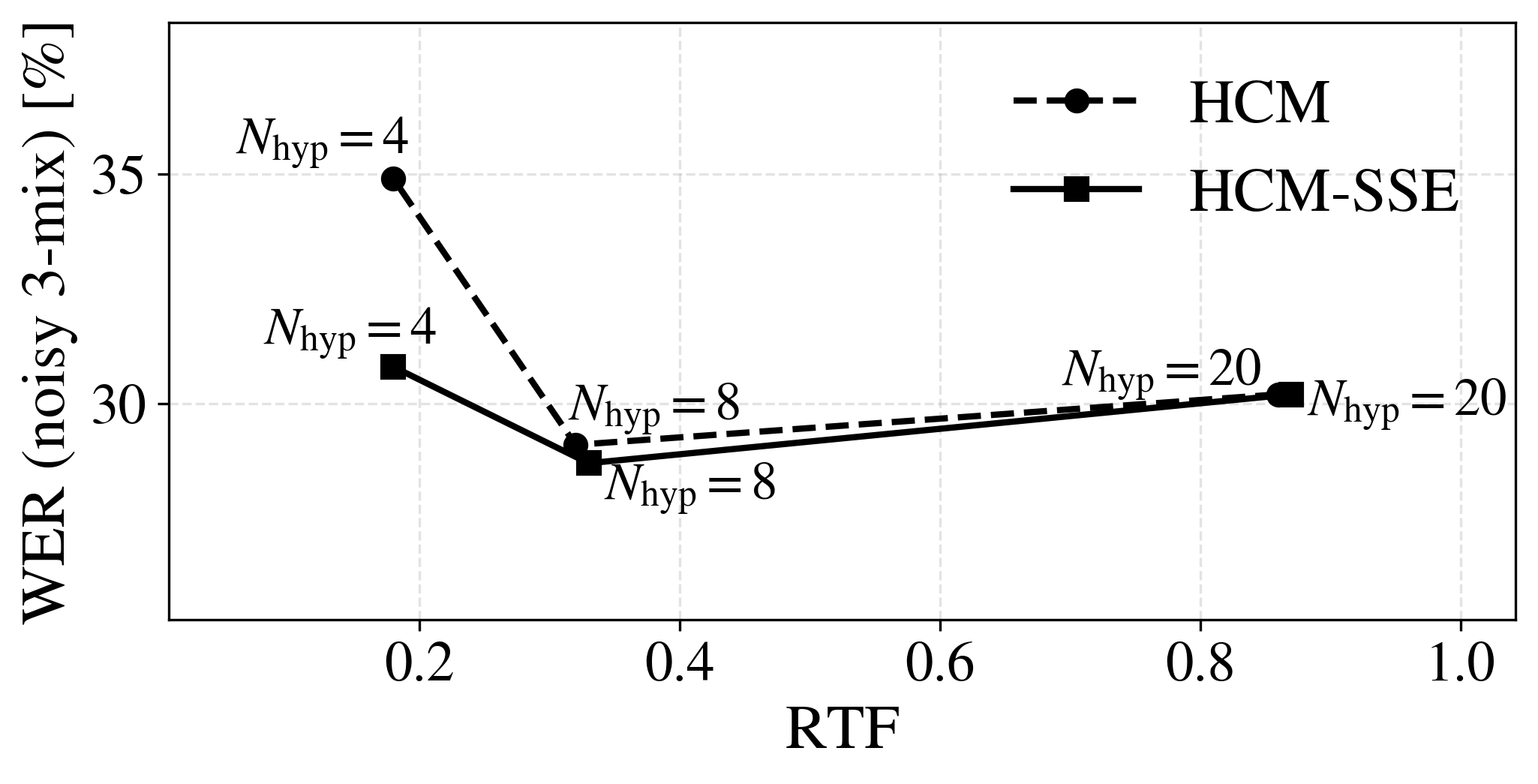}
    \vspace{-4mm}
    \caption{WER-RTF pareto figure of HCM and HCM-SSE ($\gamma = 8.0$ and $d = d_\mathrm{logcos}$). WERs on LibriMix's noisy 3-speaker-mix subset.}
  \vspace{-4mm}
  \label{fig:pareto_wer_rtf}
\end{figure}

\begin{table}[t]
\centering
\caption{WER on LibriMix subsets for HCM and HCM-SSE ($\gamma=8.0$) with $N_{\mathrm{hyp}} \in \{4, 8, 20\}$ candidates and three diversity terms (Eqs.~\eqref{eq:dist_logcos}-\eqref{eq:dist_cos}). Best WER among HCM series in each row is in \textbf{bold}.}
\label{tab:wer_reduced}
\small
\resizebox{0.8\columnwidth}{!}{%
\begin{tabular}{lccccc}
\toprule
\multirow{2}{*}{Subset}
  & \multirow{2}{*}{$N_{\mathrm{hyp}}$}
  & \multirow{2}{*}{HCM}
  & \multicolumn{3}{c}{HCM-SSE}\\
\cmidrule(lr){4-6}
 & & & $d_{\mathrm{logcos}}$ & $d_{\mathrm{L2}}$ & $d_{\mathrm{cos}}$ \\
\midrule
\multirow{3}{*}{clean 2-mix}
 & 20           & \phantom{0}4.4 & \phantom{0}4.4          & \phantom{0}4.4 & \phantom{0}4.4\\
 & \phantom{0}8 & \textbf{\phantom{0}4.3} & \phantom{0}4.4 & \phantom{0}4.4             & \phantom{0}4.4 \\
 & \phantom{0}4 & \phantom{0}6.5 & \phantom{0}4.7 & \textbf{\phantom{0}4.6}           & \phantom{0}4.7 \\
\midrule
\multirow{3}{*}{clean 3-mix}
 & 20           & 14.6 & 14.6          & 14.6 & 14.6\\
 & \phantom{0}8 & 15.6 & \textbf{14.8} & 15.6 & 15.2 \\
 & \phantom{0}4 & 23.8 & \textbf{19.2} & 21.5 & 21.3 \\
\midrule\midrule
\multirow{3}{*}{noisy 2-mix}
 & 20           & 11.8 & 11.8          & 11.8          & 11.8\\
 & \phantom{0}8 & 11.5 & \textbf{11.4} & \textbf{11.4} & \textbf{11.4} \\
 & \phantom{0}4 & 12.9 & \textbf{11.5} & 11.6          & \textbf{11.5} \\
\midrule
\multirow{3}{*}{noisy 3-mix}
 & 20           & 30.2 & 30.2          & 30.2 & 30.2 \\
 & \phantom{0}8 & 29.1 & \textbf{28.7} & 28.8 & 29.0 \\
 & \phantom{0}4 & 34.9 & \textbf{30.8} & 32.3 & 32.9 \\
\bottomrule
\end{tabular}
}
\vspace{-4mm}
\end{table}

\begin{figure}[t]
  \centering
  \vspace{-0mm}
    \includegraphics[width=0.96\linewidth]{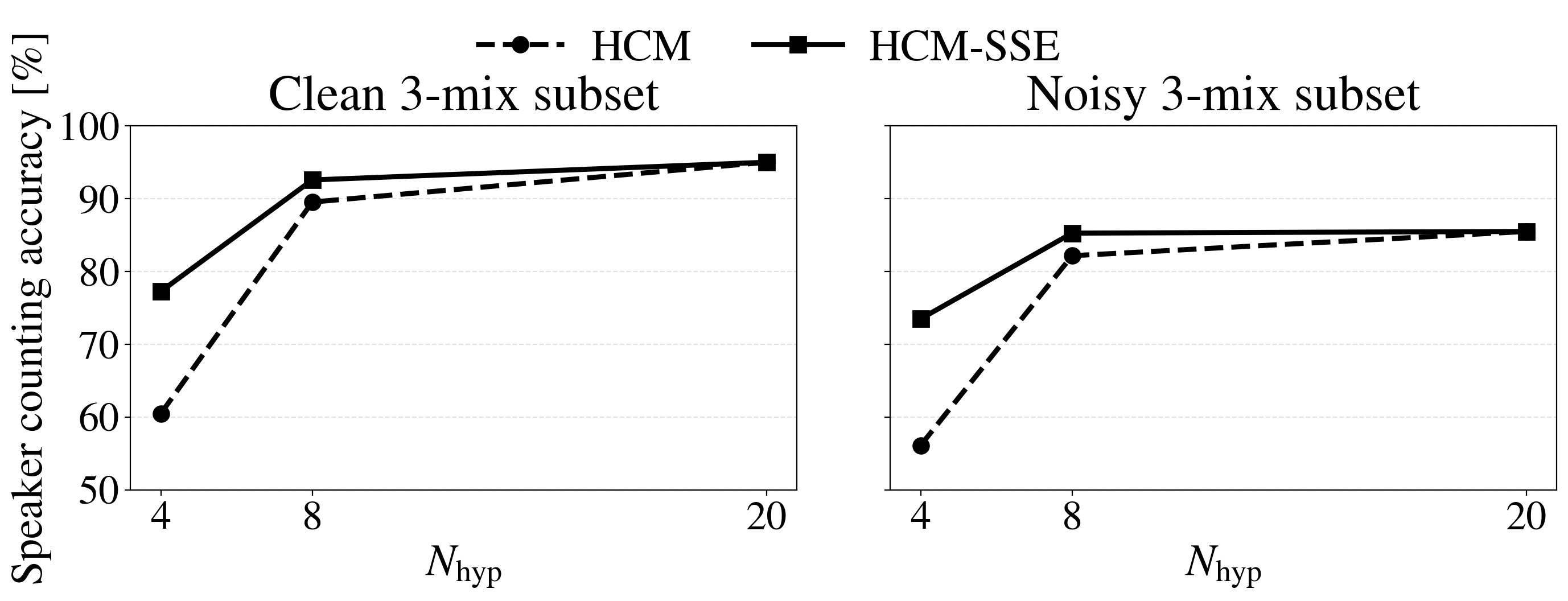}
    \vspace{-4mm}
  \caption{Speaker counting accuracy on the clean/noisy three-speaker-mix subset of LibriMix for HCM and HCM-SSE as a function of $N_{\mathrm{hyp}}$. 
  Here, HCM-SSE used $\gamma = 8.0$ and $d = d_\mathrm{logcos}$ (Eq.~\eqref{eq:pstar}, \eqref{eq:dist_logcos}).}
  \vspace{-4mm}
  \label{fig:speaker_counting_vs_nhyp}
\end{figure}

\begin{figure}[t]
  \centering
    \includegraphics[width=0.75\linewidth]{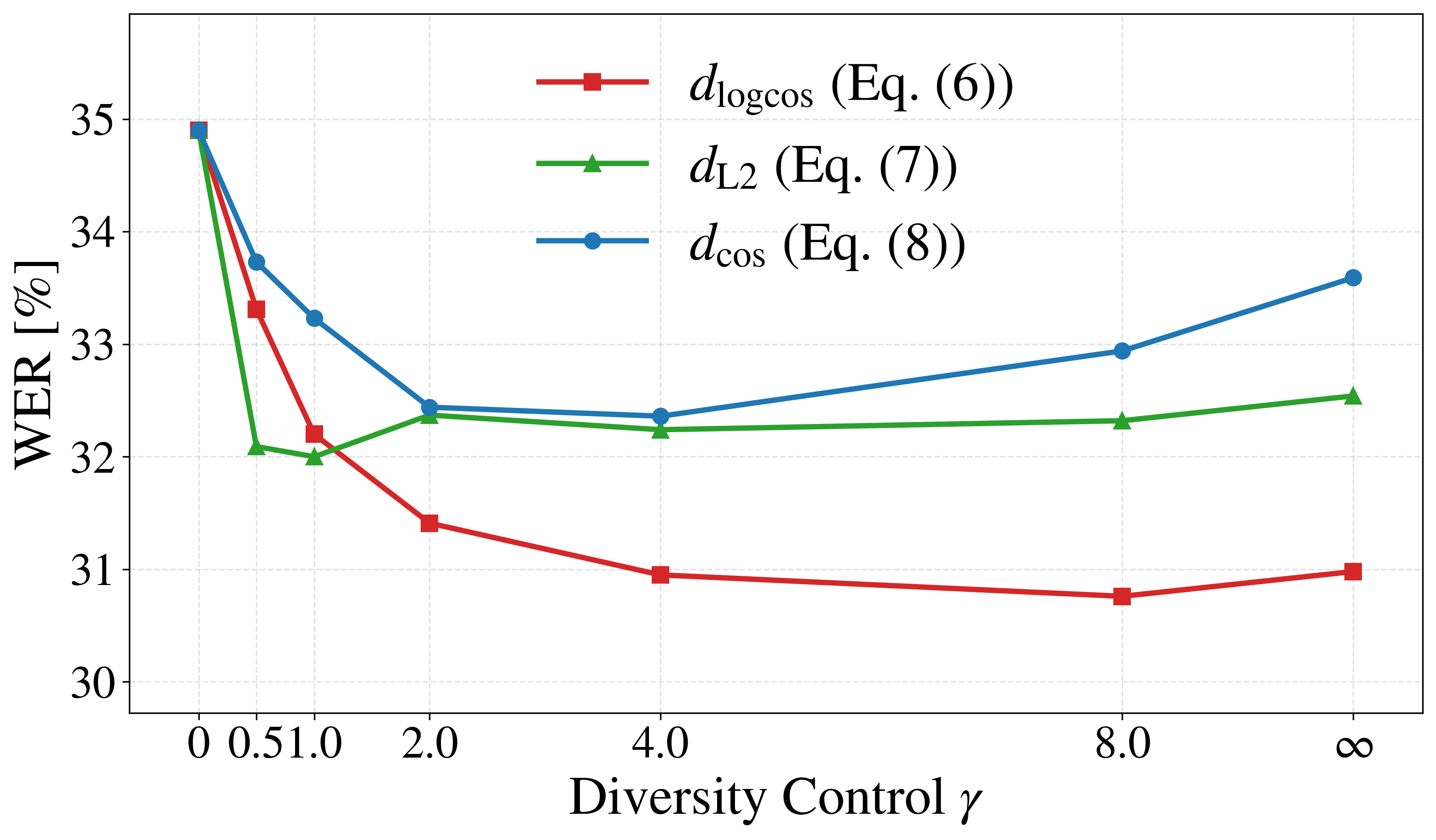}
    \vspace{-5mm}
  \caption{WER on the noisy three-speaker-mix subset of LibriMix for HCM-SSE ($N_\mathrm{hyp} = 4$) as a function of diversity control $\gamma$ (Eq.~\eqref{eq:pstar}).}
  \vspace{-5mm}
  \label{fig:gamma-ablation}
\end{figure}

\subsection{Compared Methods and Evaluation Metrics}
We compare the conventional HCM and our proposed HCM-SSE, which share the same model trained in Sec.~\ref{subsec:exp-impl} and differ only in how speaker token candidates are enumerated at inference.
For HCM-SSE, the diversity control $\gamma$ in Eq.~\eqref{eq:pstar} was set to $8.0$ by grid search on the noisy three-speaker-mix validation subset.
For the pre-selection (Sec.~\ref{subsec:cand-preselect}), $K_\mathrm{cand}$ was set to $20$, matching the baseline candidate count $N_\mathrm{hyp}$ used below.
To assess the accuracy-efficiency tradeoff in decoding, we measured the MT-ASR performance of HCM series with the number of hypotheses $N_\mathrm{hyp} = 4,8,20$, and observed the degradation as $N_\mathrm{hyp}$ decreased.
We report word error rate (WER), speaker counting accuracy, and real-time factor (RTF). 
WER is computed under permutation-invariant concatenated scoring, choosing the hypothesis-to-reference speaker permutation minimizing WER. 
RTF is the total processing time divided by the total audio duration, measured on 50 randomly sampled utterances from the clean three-speaker subset on a single NVIDIA GeForce RTX 3080 Ti GPU. 
The hypothesis listing stage~(2) (Eq.~\eqref{eq:decode_pass}) was implemented with batch decoding, generating all $N_{\mathrm{hyp}}$ speaker-conditioned hypotheses at once.

\section{Results and Discussion}
\label{sec:results}

\subsection{Multi-talker ASR Accuracy-efficiency Tradeoff}
\label{subsec:main_result}

As demonstrated by WER-RTF Pareto curves in Fig.~\ref{fig:pareto_wer_rtf} and WERs in Table~\ref{tab:wer_reduced}, HCM-SSE improved MT-ASR accuracy-efficiency tradeoff without any additional model training compared to vanilla HCM.
Fig.~\ref{fig:pareto_wer_rtf} reveals that, on the noisy three-speaker-mix subset of LibriMix, HCM-SSE with $\gamma = 8.0$ and $d = d_\mathrm{logcos}$ (Eq.~\eqref{eq:pstar}, \eqref{eq:dist_logcos}) consistently achieved lower WER at equivalent RTF.
Consequently, HCM-SSE achieved a $4.8\times$ speedup by reducing $N_{\mathrm{hyp}}$ from $20$ to $4$ (Fig.~\ref{fig:pareto_wer_rtf}) with only a marginal WER degradation, whereas vanilla HCM exhibited a substantial accuracy drop.
Table~\ref{tab:wer_reduced} details the WER of HCM and HCM-SSE as a function of $N_{\mathrm{hyp}}$ across all evaluated subsets. Under most conditions, HCM-SSE achieved lower WER than HCM at $N_{\mathrm{hyp}} = 4, 8$, and suppressed the WER degradation from the $N_{\mathrm{hyp}} = 20$ setting. 
The improvement was most pronounced on the three-speaker noisy mix. By using $d_\mathrm{logcos}$ in Eq.~\eqref{eq:dist_logcos} as diversity term in Eq.~\eqref{eq:pstar}, WER at $N_{\mathrm{hyp}} = 4$ was improved from $34.9\%$ (HCM) to $30.8\%$ (HCM-SSE).
The only exception was the clean two-speaker-mix subset at $N_{\mathrm{hyp}} = 8$, where HCM was slightly better than HCM-SSE by $0.1\%$ WER. This can be attributed to the saturated HCM performance in this case.
This MT-ASR improvement was further reflected in speaker counting accuracy. Fig.~\ref{fig:speaker_counting_vs_nhyp} shows that HCM-SSE achieved higher speaker counting accuracies in three-speaker subsets at $N_{\mathrm{hyp}} = 4, 8$ compared to HCM.

Overall, these results demonstrate that HCM-SSE reduces the required number of decoding passes from $N_{\mathrm{hyp}} = 20$ to $4$ or $8$, lowering computational cost while maintaining competitive transcription and speaker counting accuracy.


\begin{table}[t]
\centering
\caption{WER as a function of $N_\mathrm{hyp}$ on LibriMix noisy 3-speaker-mix set, Whisper small; HCM / HCM-SSE with $\gamma\,$=$\,8.0$, $d=d_{\mathrm{logcos}}$.}
\label{tab:wer_small_noisy3}
\small
\resizebox{0.45\columnwidth}{!}{%
\begin{tabular}{lcc}
\toprule
$N_{\mathrm{hyp}}$ & HCM & HCM-SSE \\
\midrule
20           & 45.1 & 45.1 \\
\phantom{0}8 & 44.2 & 44.2\\
\phantom{0}4 & 50.9 & \textbf{47.5}\\
\bottomrule
\end{tabular}
}
\vspace{-4mm}
\end{table}
\begin{table}[t]
\centering
\caption{WER on subsets of AMI utterance groups as a function of $N_\mathrm{hyp}$.
HCM and HCM-SSE ($\gamma=8.0$, $d=d_\mathrm{logcos}$) were evaluated.}
\label{tab:wer_ami}
\small
\resizebox{0.55\columnwidth}{!}{%
\begin{tabular}{lcc c}
\toprule
Subset & $N_{\mathrm{hyp}}$ & HCM & HCM-SSE \\
\midrule
\multirow{3}{*}{2-mix}
 & 20           & 23.5 & 23.5 \\
 & \phantom{0}8 & 24.0 & \textbf{23.0} \\
 & \phantom{0}4 & 27.4 & \textbf{23.8} \\
\midrule
\multirow{3}{*}{3-mix}
 & 20           & 31.9 & 31.9          \\
 & \phantom{0}8 & 35.5 & \textbf{33.0} \\
 & \phantom{0}4 & 42.0 & \textbf{37.0} \\
\midrule
\multirow{3}{*}{4-mix}
 & 20           & 52.5 & 52.5          \\
 & \phantom{0}8 & 54.1 & \textbf{53.8} \\
 & \phantom{0}4 & 59.3 & \textbf{57.1} \\
\bottomrule
\end{tabular}
}
\vspace{-4mm}
\end{table}

\begin{table}[!ht]
\centering
\vspace{-0mm}
\caption{RTF/ WER for SOT vs. HCM-SSE ($\gamma = 8.0, d = d_\mathrm{logcos}$) under varying $N_{\mathrm{hyp}}$; WERs on LibriMix noisy 2/3-speaker-mix sets.}
\label{tab:efficiency_results}
\small
\resizebox{0.58\columnwidth}{!}{%
\begin{tabular}{llcc}
\toprule
Method & $N_{\mathrm{hyp}}$ & RTF & WER \\
\midrule
SOT & -- & \textbf{0.18} & 11.9/\textbf{28.1} \\
\midrule
\multirow{3}{*}{HCM-SSE}
  & 20 & 0.87 & 11.8/30.2 \\
  & \phantom{0}8 & 0.33 & \textbf{11.4}/\underline{28.7} \\
  & \phantom{0}4 & \textbf{0.18} & \underline{11.5}/30.8 \\
\bottomrule
\end{tabular}%
}
\vspace{-4mm}
\end{table}

\subsection{Further Analysis}
\label{subsec:ablation}

\textbf{Effect of Diversity Term $d$ and Control $\gamma$.} 
As shown in Table~\ref{tab:wer_reduced}, $d_{\mathrm{logcos}}$ (Eq.~\eqref{eq:dist_logcos}) consistently yielded lower WERs than $d_{\mathrm{L2}}$ and $d_{\mathrm{cos}}$ (Eqs.~\eqref{eq:dist_l2}, \eqref{eq:dist_cos}) when $N_{\mathrm{hyp}}$ was reduced from 20 to 4 or 8, particularly on the three-speaker subsets. We attribute this to a property of $d_{\mathrm{logcos}}$: when $\mathrm{cossim}(\bm{e}_k, \bm{e}_l)$ is close to 1, i.e., speaker tokens $k$ and $l$ represent nearly identical speakers, it penalizes more strongly than $d_{\mathrm{cos}}$ or $d_{\mathrm{L2}}$, discouraging redundant candidates from being selected together.
Fig.~\ref{fig:gamma-ablation} further plots WERs on the noisy
three-speaker-mix subset as a function of $\gamma$ for HCM-SSE with
each diversity term $d$.
For $\gamma \geq 2.0$, $d_{\mathrm{logcos}}$ consistently achieved lower WER than $d_{\mathrm{L2}}$ and $d_{\mathrm{cos}}$.
Moreover, the WER variation for all diversity terms was lower in the region $\gamma \geq 2.0$ than for smaller values of $\gamma$. 
These results suggest that a stronger speaker-diversity-based penalty in Eq.~\eqref{eq:pstar} stabilizes HCM-SSE in an improved state over HCM, where $d_{\mathrm{logcos}}$ robustly maintains the most favorable accuracy-efficiency tradeoff.

\textbf{Different model and domain}. 
Table~\ref{tab:wer_small_noisy3} reports the MT-ASR result with Whisper small on the noisy three-speaker-mix subset of LibriMix.
The Whisper small evaluated here was fine-tuned on the same data and under the same conditions in Sec.~\ref{subsec:exp-data}, \ref{subsec:exp-impl}.
The result shows that reducing $N_{\mathrm{hyp}}$ from 20 to 4 increased WER from $45.1\%$ to $50.9\%$ for HCM, whereas HCM-SSE suppressed this degradation to $47.5\%$.
Table~\ref{tab:wer_ami} reports the MT-ASR result of Whisper medium on the multi-speaker subsets of AMI utterance groups. Across all subsets, HCM-SSE consistently reduced the WER degradation caused by shrinking $N_{\mathrm{hyp}}$ from 20 to 4 or 8. These results demonstrate that HCM-SSE robustly improves the accuracy-efficiency tradeoff across different model scales and on real-world conversational data.

\textbf{Comparison to SOT}.
Table~\ref{tab:efficiency_results} reports the RTF and WER of SOT and 
HCM-SSE under varying $N_{\mathrm{hyp}}$. HCM-SSE at 
$N_{\mathrm{hyp}}=4$ achieves comparable RTF but higher WER on the 
three-speaker-mix subsets, whereas $N_{\mathrm{hyp}}=8$ yields 
competitive WER at the cost of twice the decoding time. Further 
strengthening speaker diversity promotion to maintain MT-ASR performance 
under small $N_{\mathrm{hyp}}$, e.g., via post training, 
remains a promising direction for future work.

\section{Conclusion}
\label{sec:conclusion}
We addressed the accuracy-efficiency tradeoff of HCM for MT-ASR by proposing HCM-SSE, which adds a speaker-space diversity term to sequential candidate enumeration so that the hypothesis pool covers all active speakers. 
On LibriMix, HCM-SSE with $N_{\mathrm{hyp}} = 4$ recovered the WER and speaker-coverage losses of conventional HCM, while achieving a $4.8\times$ GPU decoding speed-up over $N_{\mathrm{hyp}} = 20$. 
Future work will extend HCM-SSE to streaming and long-form conversational audio via block-wise HCM with global speaker tracking.

\bibliographystyle{IEEEbib}
\bibliography{paper}

\end{document}